\documentclass{article}
\usepackage{spconf,amsmath,graphicx,hyperref}

\usepackage[T1]{fontenc}
\usepackage[utf8]{inputenc}
\usepackage{cite,url}
\usepackage{color}
\usepackage{float}
\usepackage{amssymb}
\usepackage{mathtools}

\usepackage{longtable}
\usepackage{booktabs}
\usepackage{multirow}
\usepackage{threeparttable}
\usepackage{comment}

\usepackage{arydshln}
\usepackage{microtype}
\hypersetup{hidelinks}

\usepackage{xcolor}

\title{Blind audio effects estimation with parameter-domain flow matching}
\name{Tancr\`{e}de Martinez,\
Ben Hayes}
\address{Sony Computer Science Laboratories, Paris, France}
\begin{document}
%\ninept
%

%%% for floating-environment-related spacing
\setlength{\floatsep}{8pt}
\setlength{\textfloatsep}{8pt plus 2pt minus 4pt}
\setlength{\intextsep}{8pt}
\setlength{\abovecaptionskip}{4pt} 
\setlength{\belowcaptionskip}{4pt}
\setlength{\skip\footins}{10pt}
%
%%% for equation-related spacing
\setlength{\abovedisplayskip}{6pt}
\setlength{\belowdisplayskip}{6pt}
\setlength{\abovedisplayshortskip}{6pt}
\setlength{\belowdisplayshortskip}{6pt}
\allowdisplaybreaks[4]

\maketitle
\begin{abstract}
\vspace{-1mm}
Audio effects are crucial to music production. Typically, producers work with a personal library of effects from which they construct distinct chains to achieve a desired sound.
Yet most prior approaches to automatic estimation of effect parameters are incompatible with this workflow, relying instead on fixed chains, specialised differentiable implementations, or parametric proxies.
In this work, we instead approach blind audio effects estimation in a manner that reflects this practice: given a fixed library of effects, we aim to select an ordered chain of effects to replicate the processing present in a target signal.
Naturally, this problem is ill-posed, as the multiple possible orderings and combinations create symmetries, where many different configurations can produce the same result.
We therefore adopt a generative framework based on a permutation-equivariant flow matching architecture.
Across audio reconstruction metrics and a listening test, we find that our method outperforms both regression and inference-time optimisation baselines, at a fraction of the latter's inference cost and without requiring a dry reference signal.
% It outperforms both a regression baseline and inference-time optimisation on in-domain chains across objective metrics and in a listening test, at a fraction of the latter's inference cost and without requiring a dry reference signal.
\end{abstract}
\vspace{-3mm}
\section{Introduction}\label{sec:introduction}
\vspace{-2mm}
Audio effects are essential tools for processing and manipulating sound.
They are central to music production, sound design, and audio engineering.
Commonly, a user of audio effects seeks to replicate the processing applied to a given track, such as when mixing from a reference~\cite{vanka2023adoption}.
This is a notoriously challenging task~\cite{ man2017tenyearsofautomaticmixing}, %\cite{lee2024searchingmusicmixinggraphs, man2017tenyearsofautomaticmixing},
% colonel2021reverseddsp,
requiring significant expertise when performed manually, while being difficult to automate.

As in many adjacent audio tasks, deep learning has had a considerable impact here, enabling estimation of the parameters of targeted audio effects. %~\cite{peladeau2024blindFX}.%\cite{peladeau2024blindFX, mimilakis2020oneshotparametric}.
Yet, the task poses particular challenges for deep learning approaches.
First, methods which seek to optimise perceptually-informed audio-domain loss functions require either differentiable implementations of audio effects~\cite{engel2020ddspdifferentiabledigitalsignal} or a suitable method for estimating their gradient~\cite{ramirez2021differentiablesignalprocessingblackbox}. 
%steinmetz2022style, 
Both cases are known to lead to considerable training instability~\cite{hayes2023reviewdifferentiabledigitalsignal} while also limiting the range of available effects.
Second, approaches that operate directly in the parameter domain must contend with the intrinsic ill-posedness of the optimisation problem, as multiple parameter configurations can yield perceptually identical outputs~\cite{peladeau2025distributionalFX}, leading standard regression and invariant losses to exhibit pathological behaviour.
Third, blind estimation requires the model to disentangle effects from audio content without access to a dry reference signal, requiring the model to capture a prior over unprocessed audio distribution~\cite{lee2023blindestimationaudioprocessing}. %, peladeau2024blindFX}.

\begin{figure}[t]
    \centering
    \includegraphics[width=0.95\linewidth]{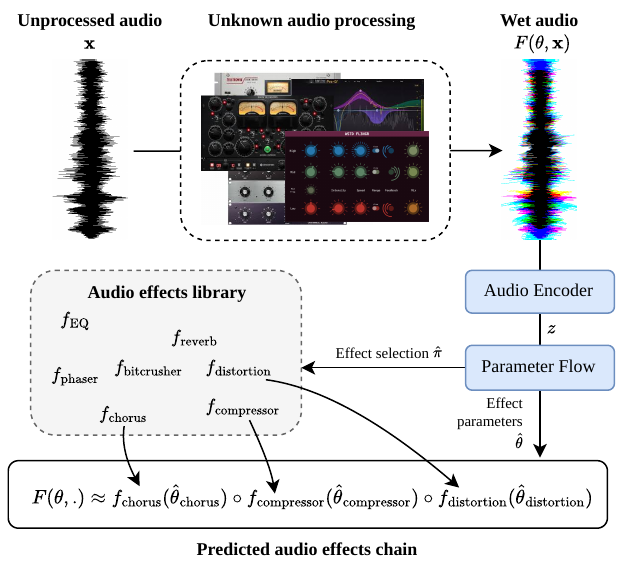}
    \caption{Audio effects estimation pipeline.
    Given a wet signal, the proposed architecture predicts and parameterises an effects chain to match its processing, from a library of effects.
    }
    \label{fig:introduction}
\end{figure}

In practice, audio engineers curate a personal library of effects, spanning
equalisers, compressors, reverbs and beyond, from which they construct bespoke chains tailored to a given recording.
To integrate with such a workflow, a tool must select effects from the library and apply them in an appropriate order, already known to be a difficult problem~\cite{wada2025hyperbolicembeddingsorderawareclassification}, and then further estimate their parameters.
Existing work addresses the resulting ill-posedness by searching the parameter
space at inference time~\cite{steinmetz2024stitocontrollingaudioeffects}, which requires audio to be rendered at every step and hence a dry signal to which to apply the candidate chain.
Here, we instead directly model the posterior over chains, allowing us to produce a chain without any renders or reference audio by sampling rather than by search.
The stochastic nature of our model permits further refinement by optional inference-time search, however.
We build on a flow matching framework from the synthesizer inversion
literature~\cite{hayes2025paramflow}, extending it to predict any ordered subset of the library.

\section{Background}\label{sec:background}
% \subsection{Audio effects estimation}
\vspace{-2.5mm}
\textit{Audio effects estimation} refers to a cluster of tasks that seek to
identify the effects applied to an audio signal, either given a reference
signal whose processing is to be imitated~\cite{steinmetz2024stitocontrollingaudioeffects}, %,koo_music_2023},
or blindly, from a wet signal
alone~\cite{lee2023blindestimationaudioprocessing}.
We address the blind setting, using a fixed library of known effect
implementations to approximate processing that may lie outside that library.
Many blind methods minimise a distance in the audio
domain~\cite{steinmetz2020auraloss}, which requires differentiable effect
implementations~\cite{engel2020ddspdifferentiabledigitalsignal,hayes2023reviewdifferentiabledigitalsignal}
or gradient estimates from stochastic perturbation~\cite{ramirez2021differentiablesignalprocessingblackbox}. %or learned proxies~\cite{steinmetz_automatic_2021}.
This restricts the library to effects for which such a surrogate exists, and inherits gradient pathologies documented for oscillatory and delay-like parameters~\cite{hayes2022sinusoidalfrequencyestimationgradient}. A second family operates directly in the parameter domain, through
regression~\cite{mimilakis2020oneshotparametric}, and so admits arbitrary black-box implementations.
ST-ITO~\cite{steinmetz2024stitocontrollingaudioeffects} likewise avoids gradients by running an evolutionary search in the latent space of AFx-Rep, an encoder trained to respond to processing rather than content.
It must therefore render audio for every candidate, and requires a signal to which to apply effects.
Later encoders pursue a similar goal~\cite{yeh2025fxencoderextractinginstrumentwiseaudio}, of which we use one as a baseline in Section~\ref{sec:experiment}.
Related blind generative work by Lee et al.~\cite{lee2023blindestimationaudioprocessing} generates audio processing graphs autoregressively, but resolves ordering ambiguity by sorting, and regresses parameters deterministically given the sampled chain.

In general, the inverse problem is ill-posed, as commuting effects and mutually compensating parameters mean that many configurations yield identical or perceptually indistinguishable output, so the posterior over parameters is multimodal.
A model trained under a squared error loss recovers the conditional mean of that posterior, which may correspond to a chain that sounds like none of the valid solutions.
This motivates modelling the full posterior as opposed to regressing a single point estimate.
Peladeau et al.~\cite{peladeau2025distributionalFX} do so for audio effects using variational normalising flows, trained by backpropagating the audio-domain gradient of the rendered output through differentiable audio effect implementations.
Their motivation matches ours, but their method relies on differentiable audio effects for supervision, which prevents application to arbitrary, real-world effects. 
We thus consider their work a parallel approach rather than a baseline.

Hayes et al.~\cite{hayes2025paramflow} learn a posterior over synthesizer parameters without differentiating through the synthesizer, using a symmetry-aware continuous normalizing flow.
Their Param2Tok module learns a tokenization that reflects synthesizer permutation symmetries, making the Transformer equivariant to any permutations to which the synthesizer is invariant.
Paired with an exchangeable base distribution, this yields a density that is \textit{invariant} to the corresponding parameter permutations~\cite{kohler2020equivariantflowsexactlikelihood}.
The model can thus represent both parameter uncertainty and symmetry-related posterior modes, rather than reducing inversion to a single point estimate.
Unlike the fixed parameter set of a single synthesizer, however, an effects chain has a variable set of active processors, which must be parameterised and ordered.
We address this in the next section.\vspace{-2.5mm}
\section{Methodology}\label{sec:methodology}
\vspace{-2.5mm}

\subsection{Problem formulation}
\vspace{-2mm}
We define our library of $n$ audio effects as a set $\mathcal{F} = \lbrace f_1, \ldots, f_n \rbrace$ of functions acting on audio signals. An audio effect chain is therefore defined by a tuple $(\mathbf{f}, \theta, \pi)$ consisting of a subset of effects $\mathbf{f} = \{f_{i_1}, \ldots, f_{i_m}\} \subseteq \mathcal{F}$, their parameters $\theta = (\theta_{i_1}, \ldots, \theta_{i_m}) \in \mathbb{R}^{d_{i_1}} \times \ldots \times \mathbb{R}^{d_{i_m}} $, where $d_i$ is the number of parameters of effect $f_i$, and an ordering $\pi \in S_m$, where $S_m$ is the symmetric group of degree $m$.
% Note maybe find another notation than d_i ....

For convenience, we can equivalently represent any such chain as a tuple over the full library $\mathcal{F}$ by augmenting each effect's parameters with a binary \textit{bypass} flag, such that when enabled, the corresponding effect acts as the identity map.
A chain is then determined by $(\theta, \pi)$ with $\theta \in \mathbb{R}^{d}$,
$d = \sum_{i=1}^{n}(d_i + 1)$, and $\pi \in S_n$.
We can apply an effects chain to an audio signal $\mathbf{x}$ as follows:
\begin{equation}
    F : (\theta, \pi, \mathbf{x})\longmapsto f_{\pi(n)}( \theta_{\pi(n)}) \circ \ldots \circ f_{\pi(1)}( \theta_{\pi(1)})(\mathbf{x}) . 
\end{equation}
%%%
Our task can then be framed as inferring $(\theta, \pi)$ from a wet signal $\mathbf{y} = F(\theta, \pi, \mathbf{x})$ alone. This inverse problem is ill-posed, as $F$ is, in general, not invertible as many $(\theta, \pi)$ pairs may produce identical wet signals from the same dry reference. 
For example, consider a library of two gain stages, $f_i: g_i \in \mathbb{R}^+ \longmapsto (\mathbf{x} \longmapsto g_i\mathbf{x})$.
The chain output $F((g_1,g_2), \pi, \mathbf{x})=g_{\pi(1)} g_{\pi(2)} \mathbf{x}$ is unchanged by any reordering of the
two effects, and unchanged by exchanging their gain values. The map is thus \textit{invariant} to both permutations.
Any $(g_1,g_2)$ with $g_1 g_2 = c$ therefore produces the same signal, and
squared error regression predicts the mean of that solution set.
Other effects, such as distortion and filtering, do not commute, so the symmetries of $p(\theta, \pi \mid \mathbf{y})$, and hence its modes, depend on which effects are active.
\vspace{-2.5mm}
\subsection{Representing the ordering}
\vspace{-2mm}
Treating the active subset and its ordering as a discrete choice would require classification over $\sum_{k=0}^{n} n!/(n-k)!$ configurations~\cite{wada2025hyperbolicembeddingsorderawareclassification}, and would treat equivalent orderings as distinct classes.
We instead encode the ordering as a vector $\mathbf{z} \in \mathbb{R}^n$
holding one value per effect and decoded as $\operatorname{argsort}(\mathbf{z})$, so that it is predicted by the same flow as $\theta$.
The target is built by drawing $n$ samples from $\mathcal{N}(0,1)$, sorting them in ascending order, and assigning the $i$-th smallest to the effect at position $i$ in the chain, so that the entries of $\mathbf{z}$ are distributed as Gaussian order statistics~\cite{david2003orderstatistics}.
For $n=3$ and a chain $(f_2, f_3, f_1)$, sorted samples $(-0.8, 0.1, 1.2)$
give $\mathbf{z} = (1.2, -0.8, 0.1)$.
Bypassed effects are placed at the tail, in ascending index order.
Being unbounded and approximately Gaussian, this target matches the
distribution the flow already produces for $\theta$, and needs no constrained parameterisation. Unlike relaxations onto the Birkhoff
polytope~\cite{mena2018sinkhorn}, our method decodes any point in $\mathbb{R}^n$ to a valid ordering, thus accommodating estimation error from the continuous flow.

\begin{figure}[t]
    \centering
    \includegraphics[width=\linewidth]{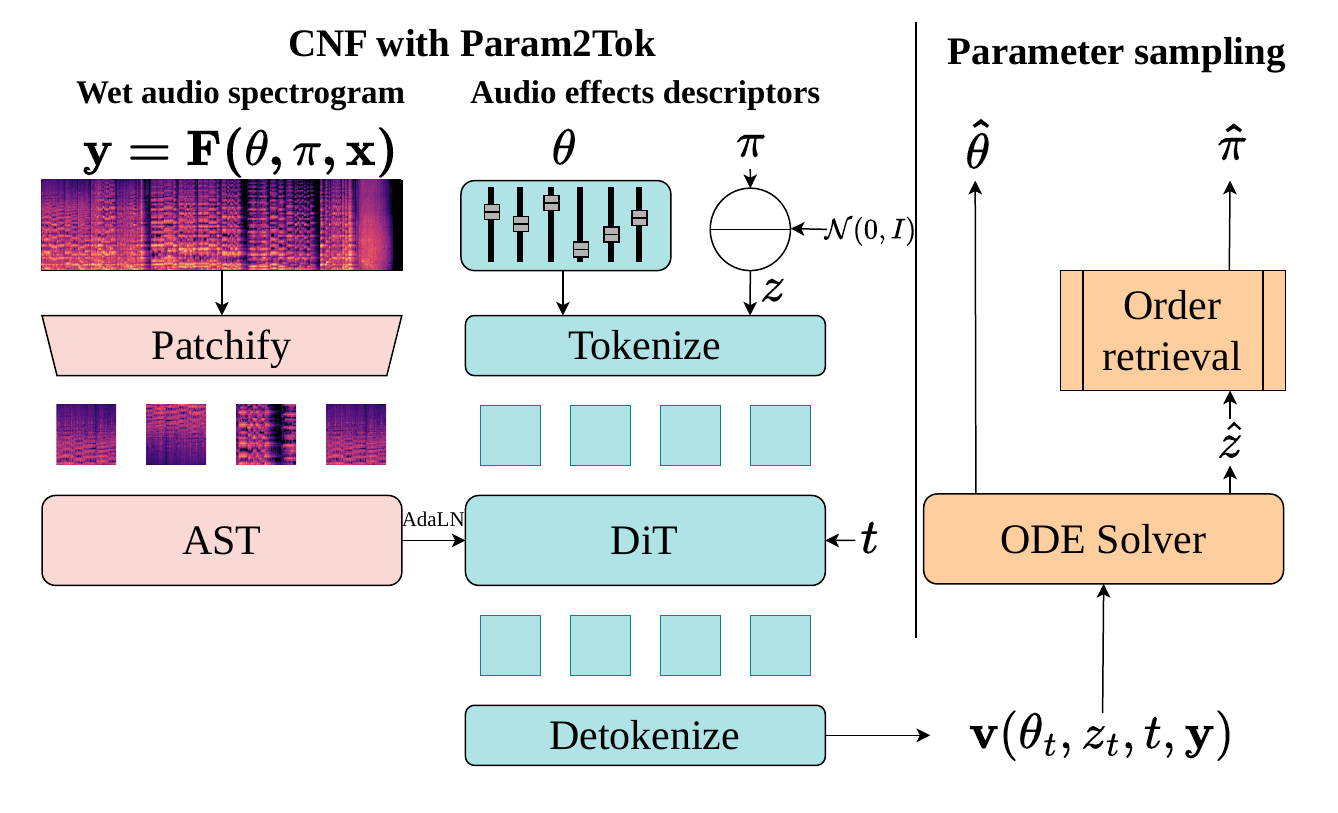}
    %\caption{Audio effect chain parameter inversion using conditional normalising flow. The ordering of the effects is retrieved from a representation estimated by the velocity field.}
    \vspace{-10mm}
    \caption{A jointly trained AST encoder conditions a DiT velocity field over a
single token sequence of parameters $\theta$ and ordering values $\mathbf{z}$.
The chain order is read off as $\operatorname{argsort}(\mathbf{z})$.}
    \label{fig:architecture}
\end{figure}
\vspace{-4mm}
\subsection{Conditional flow matching model}
\vspace{-2mm}
We model $p(\theta, \pi \mid \mathbf{y})$ with a continuous normalising flow over the concatenation $\mathbf{u} = [\theta, \mathbf{z}] \in \mathbb{R}^{d+n}$, trained by conditional flow matching~\cite{lipman2023flowmatchinggenerativemodeling}, with all effect parameters normalised to zero mean and unit variance.
Given a noise sample $\mathbf{u}_0 \sim \mathcal{N}(0, I)$ and a target
$\mathbf{u}_1$, we take the linear interpolation path $\mathbf{u}_t = (1-t)\mathbf{u}_0 + t \mathbf{u}_1$ for $t \sim \mathcal{U}[0,1]$, whose conditional velocity is constant, and regress the network onto it:
\begin{equation}
    \mathcal{L} = \mathbb{E}_{t, \mathbf{u}_0, \mathbf{u}_1, \mathbf{y}}
    \left\lVert v_\phi(\mathbf{u}_t, t, \mathbf{y}) - (\mathbf{u}_1 - \mathbf{u}_0)
    \right\rVert^2 .
\end{equation}
At inference we draw $\mathbf{u}_0$ from the prior and integrate $v_\phi$ from $t=0$ to $t=1$, then read $\theta$ and $\pi=\operatorname{argsort}(\mathbf{z})$ from the result.

%with gated attention~\cite{qiu2025gatedattentionlargelanguage
The velocity field is a DiT~\cite{peebles2023scalablediffusionmodelstransformers}, operating on one \textit{Param2Tok}~\cite{hayes2025paramflow} token per entry of $\mathbf{u}$, so that the ordering values are tokenised alongside the effect parameters and processed by the same permutation-equivariant backbone.
Conditioning on the wet signal is provided by an AST
encoder~\cite{gong2021astaudiospectrogramtransformer}, trained jointly with the flow and injected through adaptive layer normalisation.
We find joint training beneficial, as substituting a pretrained effect encoder degrades reconstruction substantially (Section~\ref{sec:indom}).
The bypass flag is modelled as a continuous parameter and thresholded at $0.5$ to quantize. 
Parameters of bypassed effects are sampled at random and kept in the loss, as masking them had no measurable effect.

\vspace{-2.5mm}
\subsection{Inference-time search}
\label{sec:search}
\vspace{-2mm}
The stochastic nature of our framework allows us to sample multiple parameter candidates, enabling inference-time search strategies.
Given a dry signal, one could render each of $K$ candidates and select the best under a paired audio distance, but the blind setting provides no such signal. We instead apply each candidate chain to an unrelated audio sample drawn from the dataset and score it by cosine similarity to the target in the encoder's latent space, which appears more sensitive to processing than to content.
Since the rendered sample shares no content with the target, the selection can only reward matching processing, and the method remains blind.
We report $K{=}1$ separately as it alone requires no audio
rendering, and cost grows linearly in $K$.

\section{Experimental setup}
\label{sec:experiment}
\begin{figure}[t]
    \centering
    \includegraphics[width=\linewidth,trim=0 20 0 0, clip]{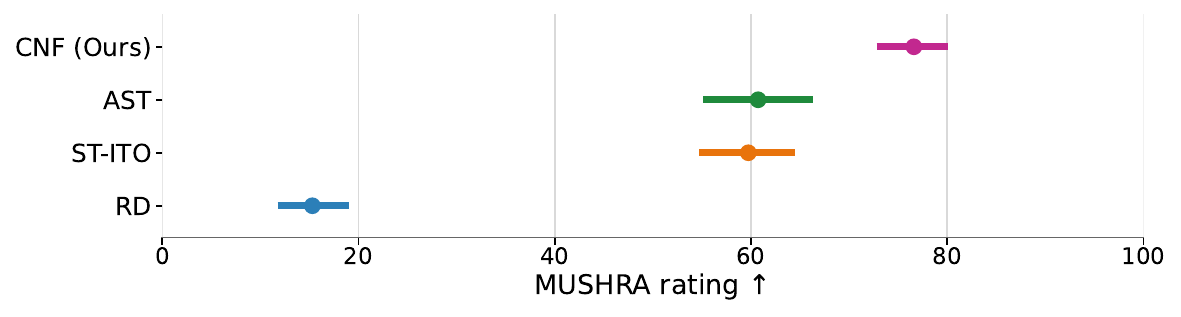}
    \vspace{-5mm}
\caption{Mean MUSHRA ratings from the listening test, on the random-order
test set, with 95\% confidence intervals. Higher is rated closer to the
target.}
    \label{fig:listening}
\end{figure}
\vspace{-2.5mm}
\noindent\textbf{Datasets:}
We train on a combination of Freesound~\cite{fonseca2017freesound} and
Jamendo~\cite{roy2025jamendomaxcaps}, approximately one million clips spanning music, speech and field recordings, each trimmed to its first non-silent four-second segment.
We hold out $10\%$ of files for validation and test, with no file-level overlap between splits, and evaluate on a fixed subset of $10{,}000$ test clips unseen during training.
\par\smallskip\noindent\textbf{Audio effects:}
We use $n = 10$ Pedalboard~\cite{sobot2021pedalboard} processors: a parametric equaliser, compressor, distortion, gain, bit crusher, clipper, chorus, delay, phaser and reverberation.
Chains are formed by sampling parameters uniformly, and an ordering as described in
Section~\ref{sec:methodology}. 
Each effect is bypassed with probability $0.5$.
Chains are generated and applied on the fly during training, and from a fixed seed for evaluation. 
\par\smallskip\noindent\textbf{Implementation:}
The AST encoder operates on mel spectrograms, and conditions a DiT trained with Adam on a single RTX 3090 GPU.
Sampling uses the Euler method with $100$ steps and classifier-free
guidance~\cite{ho2022classifierfreediffusionguidance} at scale $2.1$, enabled by dropping conditioning for $10\%$ of training samples. 
\par\smallskip\noindent\textbf{Baselines:}
\textit{CNF-Fx++} replaces the jointly trained encoder with the frozen
Fx-Encoder++~\cite{yeh2025fxencoderextractinginstrumentwiseaudio}, all else identical.
\textit{AST} is a regression baseline pairing the AST encoder with an MLP head trained under squared error on the effect parameters, following its analogue in synthesizer parameter estimation~\cite{bruford2024soundmatching}.
\textit{ST-ITO}~\cite{steinmetz2024stitocontrollingaudioeffects} performs
encoder-guided CMA-ES over the same Pedalboard parameters, with $25$ steps, a population of $16$ and $\sigma=0.2$.
Unlike our method, ST-ITO is provided the corresponding dry signal on which to render search candidates.
Each model is trained in an order-aware variant, predicting the ordering jointly, and an order-unaware variant trained on fixed-order chains.
For ST-ITO, these settings determine the search space.  
\par\smallskip\noindent\textbf{Metrics:}
Applying the estimated chain to the held-out dry signal yields a reconstruction we compare to the target by a multi-scale spectral distance (MSS) over mel spectrograms, and by the cosine similarity between framewise RMS energies as a measure of amplitude envelope agreement, both in the configuration of~\cite{hayes2025paramflow}.
\par\smallskip\noindent\textbf{Listening test:}
We ran a MUSHRA-style test~\cite{itu2015bs1534, barry2021golisten} with $30$ recruited musicians, over $10$ trials from the
random-order test set. Each trial presents the target wet signal as a labelled reference alongside the hidden reference and reconstructions from CNF $(K{=}5)$, AST and ST-ITO, applied to the same
held-out dry signal, rated for similarity on a $0$--$100$ scale.
As we are concerned with processing mismatches, we further include an anchor (RD) created by sampling random Pedalboard parameters.
Any participants who rated the hidden reference below any other system on more than $3$ trials were excluded, leaving $24$ valid listeners.

\vspace{-3mm}
\section{Results}
\label{sec:results}
\vspace{-2.5mm}
\subsection{In-domain audio effects estimation}\label{sec:indom}
\vspace{-2.5mm}
\begin{table}[t]
\centering
\footnotesize
\setlength{\tabcolsep}{3pt}
\renewcommand{\arraystretch}{0.9}
\resizebox{\columnwidth}{!}{%
\begin{tabular}{l c cc cc c}
\toprule
\multirow{2}{*}{Method} & \multirow{2}{*}{Params}
& \multicolumn{2}{c}{Order aware} & \multicolumn{2}{c}{Order unaware}
& \multirow{2}{*}{Time (s) $\downarrow$} \\
\cmidrule(lr){3-4} \cmidrule(lr){5-6}
& & MSS $\downarrow$ & RMS $\uparrow$ & MSS $\downarrow$ & RMS $\uparrow$ & \\
\midrule
\multicolumn{7}{l}{\textit{(a) Randomly ordered test chains}} \\
CNF $(K{=}1)$ & $73.6$M & $6.22$ & $0.935$ & $6.40$ & $\mathbf{0.928}$ & $5.01$ \\
CNF $(K{=}5)$ & $73.6$M & $\mathbf{5.91}$ & $\mathbf{0.936}$ & $\mathbf{6.27}$ & $0.927$ & $27.5$ \\
CNF-Fx++ \scalebox{0.7}{$(K=5)$}     & $41.1$M$^{*}$ & $9.13$ & $0.864$ & $9.35$ & $0.858$ & $33.2$ \\
AST           & $75.4$M & $6.98$ & $0.933$ & $6.42$ & $\mathbf{0.928}$ & $\mathbf{0.27}$ \\
ST-ITO        & $81.9$M$^{**}$ & $6.50$ & $0.901$ & $6.64$ & $0.896$ & $116.9$ \\
\midrule
\multicolumn{7}{l}{\textit{(b) Fixed-order test chains}} \\
CNF $(K{=}1)$ & $73.6$M & $5.98$ & $0.929$ & $5.37$ & $0.938$ & $4.97$ \\
CNF $(K{=}5)$ & $73.6$M & $\mathbf{5.72}$ & $\mathbf{0.931}$ & $\mathbf{5.22}$ & $0.939$ & $27.4$ \\
CNF-Fx++ \scalebox{0.7}{$(K=5)$}    & $41.1$M$^{*}$ & $9.25$ & $0.852$ & $8.71$ & $0.863$ & $32.7$ \\
AST           & $75.4$M & $6.91$ & $0.929$ & $5.42$ & $\mathbf{0.943}$ & $\mathbf{0.28}$ \\
ST-ITO        & $81.9$M$^{**}$ & $6.34$ & $0.895$ & $6.14$ & $0.898$ & $115.7$ \\
\bottomrule
\end{tabular}
}
\caption{Audio reconstruction on the Freesound+Jamendo test set, with chains generated in random (a) and fixed (b) order. Bold indicates the best value per column within each panel. Time is per batch of 64 on one RTX 3090. $^{*}$trainable parameters, atop a frozen $84$M encoder;
$^{**}$AFx-Rep parameters.}
\label{tab:order}
\end{table}

Table~\ref{tab:order} reports reconstruction quality on test audio processed by Pedalboard chains, generated in random (a) and fixed (b) order. Audio examples are available on our companion website.\footnote{\url{https://FXFlowMatching.github.io/}}
On randomly ordered chains, the order-aware CNF gives the lowest MSS of any method, with envelope agreement matching the best baseline.
At $K{=}1$, it already improves on both external baselines at $1/23$ of ST-ITO's inference time, without rendering audio or requiring a dry signal.
Best-of-$K$ search adds a further consistent gain at a cost linear in $K$, still a quarter of ST-ITO's.
Further, ST-ITO evaluates candidates using the original dry signal, whereas our search uses an unrelated sample. 
Without a paired signal, ST-ITO failed to converge on chains of more than approximately five effects, achieving $12.3$ MSS.

\vspace{-0.5mm}
Comparing the two panels isolates the contribution of order modelling.
The order-unaware CNF is stronger on fixed-order chains, where it is evaluated in distribution on a strictly easier problem, and weaker on randomly ordered ones: at $K{=}5$, predicting the ordering costs roughly $0.5$ MSS when the
chain topology is known a priori, and gains $0.4$ when it is not.
Blind estimation does not disclose the ordering, so the order-aware variant is the appropriate default, and the order-unaware column is better read as a ceiling than as a competitor.
The regression baseline shows no such trade-off: the order-unaware AST
    beats its order-aware counterpart on MSS in both panels, which suggests that a deterministic head cannot represent the combinatorial structure of ordering even when trained on it, and likely collapses to an order-agnostic average.

\vspace{-0.5mm}
%\cite{wang2022understandingcontrastiverepresentationlearning}
CNF-Fx++ $(K=5)$ underperforms throughout, suggesting that joint training of the encoder is important in this setting.
Probing the learnt representation supports this: over $10{,}000$ clips
processed by $150$ sampled chains, it reaches a mean cosine
similarity of $0.624$ between different audio sharing a chain, against $0.029$ across chains, whereas Fx-Encoder++ reaches $0.777$ against $0.622$.
It is thus far more discriminative of processing, which is what makes it usable as the search objective of Section~\ref{sec:search}.
\vspace{-0.5mm}
Fig.~\ref{fig:listening} reports the listening test.
Listeners place the CNF well above both baselines, with non-overlapping
intervals, while ST-ITO and AST are not separated: a modest MSS gap thus
corresponds to a clear perceptual preference.
\vspace{-2.5mm}
\subsection{Unseen VST audio effects}
\vspace{-2.5mm}
We next test whether the model can approximate effects absent from its library, applying four VST effects to the test data with random parameters, individually and as a chain.
Alongside MSS we report the Fréchet Audio
Distance~\cite{kilgour2019frechetaudiodistancemetric} over
CLAP~\cite{laionclap2023} embeddings, comparing against ST-ITO and randomly sampled Pedalboard parameters (RD).
Table~\ref{tab:ood} shows a consistent pattern, despite no out-of-distribution regularisation during training.
Where the target has a close analogue in the library, as for equalisation and compression, the CNF$(K{=}5)$ matches ST-ITO while operating without a dry reference.
Gaps appear where it does not: flanging has no counterpart in the library, and the density of MaGigaverb exceeds what the Pedalboard reverb can produce.
On the full VST chain, however, the CNF outperforms ST-ITO under both metrics, suggesting that sampling a joint posterior handles the combinatorial difficulty of multi-effect approximation better than search does.
The random baseline confirms that both methods make effect-specific choices rather than benefiting from generic spectral proximity.
\begin{table}[t]
\centering
\footnotesize
\setlength{\tabcolsep}{4pt}
\resizebox{\columnwidth}{!}{%
\renewcommand{\arraystretch}{0.95}
\begin{tabular}{l ccc ccc}
\toprule
\multirow{2}{*}{Effects} & \multicolumn{3}{c}{MSS $\downarrow$} & \multicolumn{3}{c}{CLAP FAD $\downarrow$} \\
\cmidrule(lr){2-4} \cmidrule(lr){5-7}
 & CNF$(K{=}5)$ & ST-ITO & RD & CNF$(K{=}5)$ & ST-ITO & RD\\
\midrule
3BandEQ & $4.17$ & $\mathbf{4.12}$ & $12.7$ & $\mathbf{0.007}$ & $0.010$ & $0.391$\\
ZamCompX2 & $2.53$ & $\mathbf{2.38}$ & $12.4$ & $\mathbf{0.008}$ & $0.009$ & $0.398$\\
WSTD FL3NGR & $6.75$ & $\mathbf{4.14}$ & $11.9$ & $0.178$ & $\mathbf{0.095}$ & $0.286$\\
MaGigaverb & $12.9$ & $\mathbf{10.2}$ & $16.1$ & $0.446$ & $\mathbf{0.342}$ & $1.18$\\
VST chain & $\mathbf{13.8}$ & $14.2$ & $18.2$ & $\mathbf{0.262}$ & $0.328$ & $1.56$ \\
\bottomrule
\end{tabular}
}
\caption{Unseen VST effect estimation (order-aware models;
RD: random Pedalboard parameters).
}
\label{tab:ood}
\end{table}

\vspace{-4mm}
\section{Conclusion}
\vspace{-2.5mm}
This paper presents a conditional flow matching framework for blind audio effects estimation by sampling the joint posterior over parameters and chain ordering from the wet signal alone.
% without differentiable processors and without a dry reference.
It outperforms a regression baseline and ST-ITO on in-domain chains at a fraction of the latter's cost, is clearly preferred by listeners, and
beats ST-ITO on full-chain estimation with unseen VST effects.
Its main limitation is the expressiveness of the library: effects without a
close analogue remain difficult to approximate.
Future work will explore richer libraries, the learnt content-invariant
embeddings, and per-stem chain recovery from a full
mix~\cite{lee2023blindestimationaudioprocessing}.
\newpage
{
\small
\section{COMPLIANCE WITH ETHICAL STANDARDS}
\vspace{-1mm}
All participants provided informed consent for their participation. Data was collected in line with the principles of the Declaration of Helsinki.
}
\vspace{-2mm}
{
\small
\bibliographystyle{IEEEbib}
\bibliography{strings,refs} %,ben_references}
}

\end{document}